\pdfoutput=1
\documentclass[aps,prl,reprint,longbibliography]{revtex4-2}
\usepackage{amsmath,amssymb,graphicx}
\usepackage{xcolor}
\usepackage[unicode,colorlinks,citecolor=blue,urlcolor=blue]{hyperref}

\renewcommand{\Re}{\operatorname{Re}}
\renewcommand{\phi}{\varphi}
\newcommand{\rmi}{\mathrm{i}}
\newcommand{\rmd}{\mathrm{d}}
\newcommand{\e}{\mathrm{e}}
\def\expavg{0.42}\def\experr{0.05}\def\fitlo{2.2}\def\fithi{15}\def\corehoursmax{15\,000}\def\ntrajmaxround{2500}
\def\explate{0.54}\def\explateerr{0.05}\def\latelo{100}\def\latehi{1000}

\def\taustar{2.1}\def\emitlo{0.88}\def\emithi{0.90}
\def\smallNz{3.6}\def\smallNdslope{0.070}\def\smallNtrajsixteen{20\,800}
\def\smallNtrajtwentyfour{321}

\begin{document}

\title{Kinetics of many-body subradiance in atom chains with strong hopping}

\author{Alexander N. Poddubny}
\affiliation{Department of Physics of Complex Systems, Weizmann Institute of Science, Rehovot 7610001, Israel}

\date{\today}

\begin{abstract}
We numerically study the spontaneous emission from a periodic subwavelength chain of $N$ two-level atoms collectively emitting photons into free space. We reveal two general features of the decay kinetics in the regime of strong nearest-neighbor hopping between the atoms.
First, while the initial decay is nonuniversal and sensitive to the array period $d$, the total number of photons emitted  after about $2$--$2.6$ atom lifetimes $1/\Gamma_{0}$ is  close to $0.89N$ regardless of the array period. Second, in the following many-body subradiance regime, the decay for strongly subwavelength arrays is approximately algebraic, $n_{\rm exc}(\tau)\propto1/\tau^{\alpha}$, but with a decay exponent $\alpha$ that drifts towards the value $1/2$ at very long times in a non-monotonic way, starting from the lower quasi-universal value $\alpha=\expavg\pm\experr$ and having a non-universal maximum above $1/2$.   Numerical calculations based on many-body configuration sampling are supported by an analytical kinetic description. The fact that our analysis also involved state-of-the-art generative artificial intelligence models and intensive numerical calculations,  and yielded intermediate decay exponents $\alpha$ of about $0.42$ may indicate  that the study of collective dissipation processes in strongly interacting systems is related to the Great Question of Life, the Universe and Everything.
\end{abstract}

\maketitle

Superradiance and subradiance are basic collective dissipation phenomena in arrays of quantum light emitters~\cite{Dicke1954,Sheremet2023}. An array of two-level atoms, initially fully excited, exhibits a superradiant burst~\cite{Dicke1954,Mok2026}, resulting from the constructive interference of photons emitted from different atoms. The typical rate of photon emission for an $N$-atom array is $N\Gamma_0$, that is, $N$ times larger than for an individual atom. However, in disordered atom clouds the superradiant burst is known to be suppressed by the short-range dipole-dipole interactions to some extent~\cite{Gross1982,Sutherland2017}. Moreover, the interactions destroy the permutation symmetry and lead to the subradiant tail that follows the initial burst~\cite{Douglas2026,Ferioli2021,Winter2026,Windt2026}.
For dense disordered atom arrays, the dipole-dipole interactions lead to the formation of dimer excitations between closely spaced atoms~\cite{Andreoli2021,Skipetrov2014} that detune the resonance frequencies away from the bare atomic resonances and suppress the collective effects involving multiple atoms.

The situation is qualitatively different in periodic atom arrays, which have recently become experimentally available~\cite{Rui2020,Glicenstein2020,Douglas2026}. In the few-excitation regime, the dipole-dipole interactions lead to an overall collective shift of the atomic resonance frequency and do not destroy the collective modes. The role of strong dipole-dipole interactions in superradiance and subradiance in the truly many-body excitation regime remains poorly understood. Recent numerical calculations, performed for relatively small arrays~\cite{Lagnese2026}, suggest an algebraic power decay law {$n_{\rm exc}(\tau)\propto1/\tau^{0.33}$} of the number of excitations in the many-body subradiant tail. Such a power exponent has been numerically observed also for 1D chains, which is a puzzling behavior that seems to be not in accord with the earlier predictions~\cite{AsenjoGarcia2017,Albrecht2019,Henriet2019,Zhang2019,Zhang2022} based on the fermionized descriptions of the subradiant hard-core bosons. Indeed, for the wave vector $k$ near the edge of the Brillouin zone, $k=\pi$, the decay rate of the noninteracting excitations scales as $\Delta k^{2}\equiv (\pi-k)^2$, which suggests an $n_{\rm exc}(\tau)\propto1/\sqrt{\tau}$ scaling for a homogeneously decaying distribution, {$n_{\rm exc}(\tau)=\sum_k f_k\,\e^{-\Delta k^{2}\tau/[4(N+1)]}\propto1/\sqrt\tau$, where $f_k$ are the initial mode occupations, smooth and nonzero at $k=\pi$.} 
Here, {$\Gamma_0$ is the single-atom decay rate, and the dimensionless time is $\tau=\Gamma_0t$.} 
The question of many-body subradiance hence may be  a fundamental challenge for the nonequilibrium many-body physics.

\begin{figure}[t]
\centering
\includegraphics{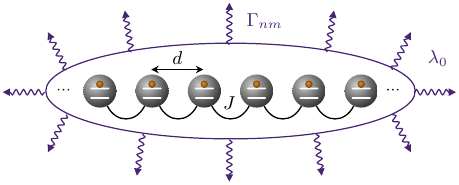}
\caption{Schematic of a chain of $N$ two-level atoms with spacing $d$ and nearest-neighbor hopping $J$. The atoms emit at wavelength $\lambda_0$ with collective decay matrix $\Gamma_{nm}$.}
\label{fig:array}
\end{figure}

We try to address this question by neglecting the next-nearest-neighbor hoppings in the coupled atom chain and retaining only strong nearest-neighbor hoppings, as shown in Fig.~\ref{fig:array}. Such a system is characterized by the Hamiltonian 
{\begin{equation}\label{eq:H}
H=J\sum_{n=1}^{N-1}\big(\sigma_n^+\sigma_{n+1}^-+\sigma_{n+1}^+\sigma_n^-\big)
\end{equation}}%
and admits an exactly integrable fermionized description~{\cite{Lieb1963}}. Here, $\sigma_n^-$ is the lowering operator of atom $n$, and $J\gg\Gamma_0$ is the hopping parameter. The effect of loss on  a strongly correlated fermionized system is known to be very subtle~\cite{BouchouleDubail2022,Bouchoule2020,GarciaRipoll2009,Rossini2021,Rosso2022,Marche2024,Riggio2024,Lumia2025,Marche2026}. Even a local loss for the atoms acts nonlocally on the fermions. Correlated weakly collective loss, localized on pairs of nearest neighbors~{\cite{Begg2024, Pocklington2025,Marche2026}}, has recently been shown to lead to universal logarithmic corrections to the decay law~\cite{Daraban2026}. The role of fully collective loss, involving all the atoms, has not been discussed in the literature, to the best of our knowledge.

\begin{figure}[t]
\centering
\includegraphics{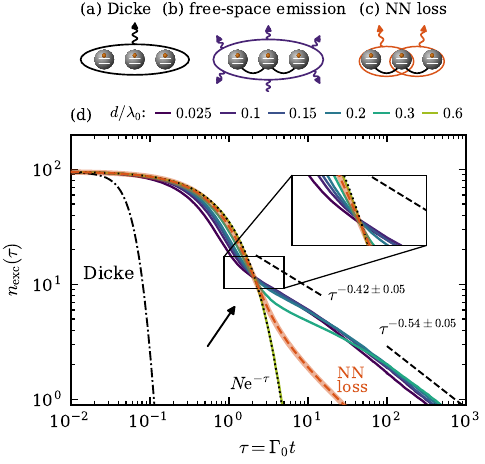}
\caption{Many-body decay dynamics in several setups. (a) Permutation-invariant Dicke decay through one collective channel, without hopping. (b) The chain of Fig.~\ref{fig:array}, with nearest-neighbor hopping and emission into free space. (c) Nearest-neighbor hopping with nearest-neighbor correlated loss~\cite{Pocklington2025,Daraban2026}. (d) Number of excitations remaining in a chain of $N=96$ atoms in the strong-hopping limit. Colors indicate the period of {free-space model (b)} in units of the emission wavelength. Each dashed line shows the mean slope and geometric mean amplitude of the three small-period fits in its time window [Eq.~\eqref{eq:exp} and $n_{\rm exc}\propto\tau^{-\explate\pm\explateerr}$ for $\latelo\leq\tau\leq\latehi$], shifted upward by a factor of $1.6$ for visibility. The dotted curve corresponds to independent atoms, $n_{\rm exc}=N\e^{-\tau}$. The dash-dotted curve corresponds to the {Dicke model (a)}, $J=0$ and $\Gamma_{nm}=\Gamma_0$. Orange curves correspond to the {correlated nearest-neighbor loss (c)}. The thick pale solid line shows the calculation following Ref.~\cite{Pocklington2025} for $J=100\Gamma_0$, and the thin dashed line shows the predictions of the GGE kinetic equation, Eq.~\eqref{eq:kinetic}. Arrow indicates the time $\tau^{*}$ at which all strong-hopping decay curves reach approximately the same $n_{\rm exc}=0.11N$. The inset shows the zoomed-in region near $\tau^{*}$ for $0.9\leq\tau\leq5$ and $9\leq n_{\rm exc}\leq17$. Configuration sampling with 48 sweeps, up to $\ntrajmaxround$ trajectories per period.
}
\label{fig:nt}
\end{figure}

Here, we present a numerical and semianalytical study of the collective loss in the truly many-body regime of $N\sim 100$ atoms with $J\gg\Gamma_0$. As expected, we find two-stage decay dynamics consisting of an initial decay on the timescale $1/\Gamma_0$ (the fast Dicke decay on the timescale $1/(N\Gamma_0)$ is suppressed by the strong hopping), followed by a slowly decaying algebraic tail. However, the behavior is quite nontrivial. First, while the shape of the initial decay does depend on the array period, the number of photons emitted during this stage 
 after the time of $\tau^{*}\approx2$--$2.6$ is approximately universal and weakly depends on the photon bath.
 Whether the array is in free space, in a fast cavity, or exhibits a correlated pair decay~\cite{Daraban2026},
after the time of  $t^{*}\approx(2\text{--}2.6)/\Gamma_0$, about $90\%$ of photons are emitted, see the arrow in Fig.~\ref{fig:nt}. Second, for strongly subwavelength arrays with $d\lesssim0.2\lambda_0$, the algebraic tail shows a slowly and non-monotonically varying common exponent that starts  with a minimum around $\expavg$, crosses the expected universal value of $1/2$, and only then saturates back towards $1/2$ in a non-monotonic fashion. The initial stage of the subradiant decay is still  surprisingly universal: the curves follow each other  with the exponent $\expavg\pm \experr$ with a precision of about 10\% while remaining in the multiply excited regime, see the dark blue curves in Fig.~\ref{fig:nt} and in its inset. In other words, the collective decay process for the fermionized excitations demonstrates several common features: the  number of photons emitted during the initial fast stage that has a mostly fixed duration, as well as the initial and final exponents of the late-time power decay (but not the intermediate exponent). While one-dimensional systems are well known to be special, we find this collective behavior highly nontrivial and unexpected for such a simple setup.

\textit{Model and calculation.}---Our system is formally described by the Lindblad master equation~{\cite{Lehmberg1970}} {for the density matrix $\rho$ of the atoms, all initially excited,}
{\begin{multline}\label{eq:master}
\frac{\rmd\rho}{\rmd t}=-\rmi[H,\rho]+\sum_{n,m=1}^N\Gamma_{nm}\\
{}\times\Big(\sigma_m^-\rho\,\sigma_n^+{-\tfrac12\sigma_n^+\sigma_m^-\rho-\tfrac12\rho\,\sigma_n^+\sigma_m^-}\Big),
\end{multline}}%
and, for dipoles parallel to the chain, the collective decay matrix is
{\begin{equation}\label{eq:gamma}
\frac{\Gamma_{nm}}{\Gamma_0}=3\,\frac{\sin {\phi_{nm}}-{\phi_{nm}}\cos {\phi_{nm}}}{(\phi_{nm})^3}
\quad(n\ne m),
\end{equation}}%
where $\phi_{nm}=2\pi d\,|n-m|/\lambda_0$ and $\Gamma_{nn}=\Gamma_0$.
We use the usual Markovian and rotating-wave approximations.

In the considered regime of $J\gg\Gamma_0$, the traditional quantum optics approaches are not applicable. The permutation symmetry is strongly broken. The semiclassical phase-space methods~\cite{Huber2022, Huber2021,Schachenmayer2015} cannot handle subradiance and strong entanglement. Even the neural {quantum} state methods~\cite{Lagnese2026} seem to struggle with the strong entanglement (at least, for much harder, non-integrable models with long-range hoppings). However, in the strong-hopping limit, we can rely on the   exactly known  many-body eigenstates of the Hamiltonian~\eqref{eq:H} . These are just free-fermion excitations described by the annihilation operator {$c_k$ of the standing wave with dimensionless wave number $k$, obtained by the Jordan--Wigner transformation with site operators $c_n$:}
{\begin{equation}\label{eq:modes}
\begin{aligned}
\sigma_n^-&=\prod_{m<n}(1-2c_m^\dag c_m^{\vphantom{\dag}})\,c_n,\qquad
c_k=\sum_{n=1}^N{\psi_k}(n)c_n,\\
{\psi_k}(n)&=\sqrt{\frac{2}{N+1}}\sin(kn),\qquad
k=\frac{\pi \nu}{N+1},
\end{aligned}
\end{equation}}%
{where $\omega_k=2J\cos k$ is the energy of the mode with momentum $k$, $\nu=1,\ldots,N$.} Hence, the system can be solved by solving the classical rate equation for the collective quantum jumps happening between the known many-body configurations. {As $|J|/\Gamma_0\to\infty$, coherences between configurations of different energies average out. 

When coherences are neglected, the probability $P_A$ of the Slater determinant $|A\rangle$ with occupied modes $A$ obeys a seemingly simple rate equation}
{\begin{equation}\label{eq:rate}
\begin{aligned}
\frac{\rmd P_A}{\rmd\tau}&=\sum_{A'}\big(W_{A'A}P_{A'}-W_{AA'}P_A\big),\\
W_{AA'}&=\sum_{n,m}\frac{\Gamma_{nm}}{\Gamma_0}
\langle A|\sigma_n^+|A'\rangle\langle A'|\sigma_m^-|A\rangle ,
\end{aligned}
\end{equation}}%
{where $W_{AA'}$ is the rate from of the transition $A$ to $A'$,  removing one excitation and emitting a photon.} Such a process admits a fast {kinetic Monte Carlo simulation}~\cite{Vorberg2013,Vorberg2015}{: a trajectory is a sequence of Slater determinants, see Supplementary Sec.~\ref{app:conf} for more details.} 
{Crucially, this approximation also neglects} coherences within degenerate energy levels. Most of these degeneracies arise because $\omega_k+\omega_{\pi-k}=0$, all pairs with momenta  $k$ and $\pi-k$ have the same energy. The limitations of dropping coherences are discussed in Sec.~\ref{app:conf} of the Supplemental Material. We  compared the kinetic Monte-Carlo method with the rigorous Monte Carlo quantum trajectory simulations for small arrays with $N=16$ and $N=24$ atoms. They agree reasonably well, although the differences due to neglected coherences are visible. While we see no way at present to reliably test the effect of dropped coherences in singnificantly larger arrays, we believe the configuration simulation results are worth studying on their own.

\begin{figure*}[t]
\centering
\includegraphics{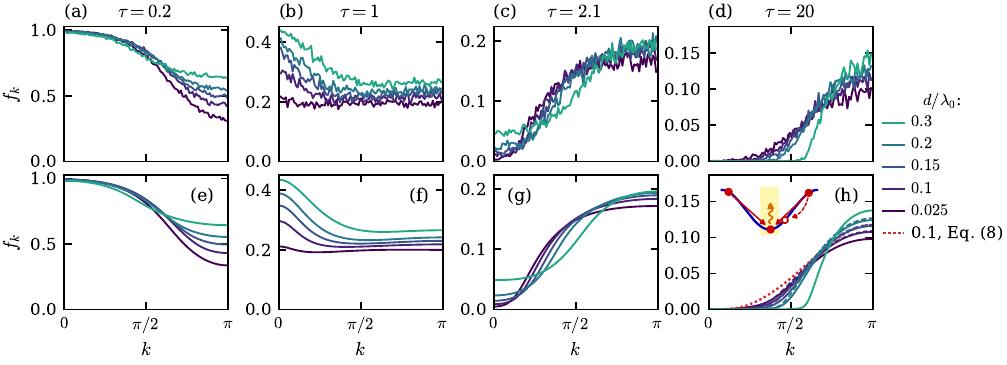}
\caption{Fermion mode occupations $f_k$ in a chain of $N=96$ at successive times $\tau\simeq0.2$, 1, {2.1}, and 20{. Column (c) is close to the time $\tau^*$ marked by the arrow in Fig.~\ref{fig:nt}(d)}. Colors indicate the array period. (a)--(d) Results of the configuration sampling of Eq.~\eqref{eq:rate} with 48 sweeps and up to $\ntrajmaxround$ trajectories per period. (e)--(h) Predictions of the kinetic equation, Eq.~\eqref{eq:kinetic}. Dashed curves in (h) show the two-body kinetic equation, Eq.~\eqref{eq:ringkin} {in the End Matter}, initialized at $\tau_0=2$ with the occupations of Eq.~\eqref{eq:kinetic} for $0.1\lambda_0\leq d\leq0.2\lambda_0$. The red dotted curve in (h) shows the pair-loss law, Eq.~\eqref{eq:pairlaw}, for $d=0.1\lambda_0$, initialized in the same way.  {Inset in (h) schematically shows the pair decay process on the dispersion curve $\omega_{k}$.}}
\label{fig:modes}
\end{figure*}
\textit{Numerical results for the many-body decay dynamics.}---{ The numerical solution of the rate equation~\eqref{eq:rate},} is shown in Fig.~\ref{fig:nt} {for $N=96$ and  periods between $0.025\lambda_0$ and $0.6\lambda_0$, with up to $\ntrajmaxround$ trajectories of Eq.~\eqref{eq:rate} per period through $\tau=100$}. {For comparison, Fig.~\ref{fig:nt} also shows the permutation-invariant case $J=0$, $\Gamma_{nm}=\Gamma_0$, where the state stays in the symmetric Dicke subspace and the probabilities of $n_{\rm exc}$ excitations obey a rate equation with the decay rates $\Gamma_0n_{\rm exc}(N-n_{\rm exc}+1)$~\cite{Dicke1954,Gross1982} and no subradiant tails exist.} 

Our main findings are the universal features of the  two-stage decay process \cite{Marche2024} with the number of photons emitted at the first fast {quasi-superradiant} stage independent of the array period {(between $\emitlo N$ and $\emithi N$ at $2\leq\tau\leq3$ for $d\leq0.2\lambda_0$). The arrow in Fig.~\ref{fig:nt}(d) marks the time $\tau^{*}\approx\taustar$ where all decay curves reach approximately the same $n_{\rm exc}\approx11\approx 0.11N$, see also the inset.} 

This behavior also exists in the nearest-neighbor hopping model  with a correlated nearest-neighbor loss, $\Gamma_{nn}=\Gamma_0$ and $\Gamma_{n,n\pm1}=\eta\Gamma_0/2$ except 
except $\Gamma_{11}=\Gamma_{NN}=\Gamma_0/2$ at the chain ends, illustrated in Fig.~\ref{fig:nt}(c)~\cite{Pocklington2025,Marche2026,Daraban2026}.
The corresponding  orange curve in Fig.~\ref{fig:nt} has been computed following Ref.~\cite{Pocklington2025} for $J=100\Gamma_0$. 
For small values of $\eta$,   the  time $\tau^*\approx2.56$ can be derived perturbatively, see the End Matter{, and is independent of $J/\Gamma_{0}$}. 
Qualitatively, starting from a state without coherences between the atoms, the collective nearest-neighbor loss speeds up the decay of an inverted array and slows down the decay of a non-inverted one, so that the two effects cancel at a certain time. Interestingly, the same behavior is also seen for independent decay, $n_{\rm exc}=N\e^{-\tau}$, and for the decay with the spacing above $\lambda_{0}/2$, where no subradiance is possible due to the fast free-space emission.

 The fast initial decay stage is followed by a close-to-algebraic decay with a slowly varying exponent {(see Fig.~\ref{fig:ring} in the End Matter)}. {Fitting $\ln n_{\rm exc}$ against $\ln\tau$ on $\fitlo\leq\tau\leq\fithi$ and averaging the slopes for the three periods below $0.2\lambda_0$ gives}
{\begin{equation}\label{eq:exp}
n_{\rm exc}(\tau)\propto\tau^{-\expavg\pm\experr}.
\end{equation}}%
During this decay, the dynamics for different periods below $0.2\lambda_{0} $are close to each other.
This is quite surprising since the initial decay process for these curves differs.
 At a later stage, the decay somewhat speeds up; the exponent flows from the value of $\expavg$ to a larger value, and eventually the decay process becomes less universal, and the curves somewhat diverge. {Over $\latelo\leq\tau\leq\latehi$, the same fit gives $n_{\rm exc}(\tau)\propto\tau^{-\explate\pm\explateerr}$.}

\textit{Generalized {Gibbs} ensemble and kinetic equation.}---In order to describe this decay process without performing the many-body calculations, we can use the method of the generalized Gibbs ensemble (GGE)~\cite{Rigol2007,BouchouleDubail2022,Lange2017,Lange2018,Bouchoule2020,Rossini2021,Rosso2022,Riggio2024,Lumia2025,Marche2026,Daraban2026}. In this approach{, the state at every time is approximated by a GGE in which the mode occupations are independent. Writing $\hat n_k=c_k^\dag c_k^{\vphantom{\dag}}$, $f_k=\langle\hat n_k\rangle$, and $n_{\rm exc}=\sum_k f_k$, we have}
{\begin{equation}\label{eq:kinetic}
\begin{aligned}
\rho_{\rm GGE}&\propto\exp\!\Big(-\sum_k\lambda_k\hat n_k\Big),\\
\frac{\rmd f_k}{\rmd\tau}&=\sum_{n,m}\frac{\Gamma_{nm}}{\Gamma_0}
\Re\big\langle\sigma_n^+[\hat n_k,\sigma_m^-]\big\rangle .
\end{aligned}
\end{equation}}%
{The averages are taken in $\rho_{\rm GGE}$, with multipliers $\lambda_k$ fixed by the instantaneous occupations $f_k$. Since $\rho_{\rm GGE}$ is Gaussian in the fermions, Wick's theorem reduces the string averages produced by Eq.~\eqref{eq:modes} to determinants of the covariance matrix that can be evaluated in polynomial time. Unlike the configuration sampling of Eq.~\eqref{eq:rate}, which follows individual Slater determinants $|A\rangle$, Eq.~\eqref{eq:kinetic} neglects the correlations between the occupations $f_k$ of different modes, which can be well seen at small $N$. More details are given in the {Supplemental Material}.} 

To summarize the discussion of the methods, instead of numerically not feasible full density-matrix simulation  of Eq.~\eqref{eq:master}, in the strong nearest-neighbor hopping limit one can perform  a  many-body {configuration simulation}, that can be in turn reduced to the solution of the kinetic equation for the populations $f_k$ of the fermionic modes. This calculation can be done in {about one to four minutes to $\tau=100$} on a {single core of our computing} cluster, while the {full simulation} for Fig.~\ref{fig:nt} took up to an estimated $\corehoursmax$ core-hours per curve {to $\tau=1000$}, {with up to $\ntrajmaxround$ trajectories per period through $\tau=100$. The  decay dynamics from the kinetic equation are shown in Fig.~\ref{fig:stringsnt} in the {Supplemental Material} and quantitatively agree with the results of the configuration runs.

Figure~\ref{fig:modes} presents the snapshots of the fermion populations at several stages of the decay dynamics. Different columns correspond to different time snapshots. At {$\tau\simeq1$}, we observe a relatively fast collective decay, with the fermion populations bunched inside and around the light cone {$|k|\lesssim q_c=2\pi d/\lambda_{0}$ [inset of Fig.~\ref{fig:ring}(a) {in the End Matter}]. After those fast emitting modes are depleted, the population distribution changes qualitatively --- it has a maximum at $k=\pi$, corresponding to the long-living subradiant excitations. This distribution retains its shape and decays towards zero during the whole subradiant stage.

The GGE approach also allows {one} to obtain approximate analytical results for the decay dynamics {at late times}. The main contribution to the decay process is the two-particle scattering, illustrated in the inset of Fig.~\ref{fig:modes}(h). {Two excitations near $k=\pi$ can emit a photon and leave one excitation inside the light cone, so that the momentum along the chain is approximately conserved. If that remaining excitation decays promptly, both initial excitations are lost. In line with earlier works~{\cite{Henriet2019,Zhang2019,Rossini2021,Rusconi2021,Wang2025,Marche2026,Daraban2026}}}, 
this can be described by a kinetic equation with a pair-loss process:
\begin{equation}\label{eq:pairlaw}
\frac{\rmd f_k}{\rmd\tau}=-\frac{f_k}{4(N+1)}
\sum_{k'}(\Delta k^2+\Delta k'^2)f_{k'}\:,
\end{equation}
where {$\Delta k=\pi-k$, and $\Delta k^2/[4(N+1)]$ is the single-excitation decay rate near $k=\pi$ in units of $\Gamma_0$. Equation~\eqref{eq:pairlaw} holds for a narrow light cone, $q_c\ll1$.} It results in the long-time scaling  $n_{\rm exc}\propto\langle\Delta k^2\rangle\propto\tau^{-1/2}$ 
for the number of excitations and for the  second moment of the peak, $\langle\Delta k^2\rangle=\sum_k{\Delta k^2}f_k/n_{\rm exc}$.} A more detailed derivation is presented in the End Matter.
We have used the populations obtained after the initial fast decay stage as the initial condition for Eq.~\eqref{eq:pairlaw} at {$\tau_0=2\approx \tau^{*}$} to predict the time evolution at later times and compare it with the many-body GGE kinetic equation. The corresponding distribution, following from Eq.~\eqref{eq:pairlaw}, is shown in {Fig.~\ref{fig:modes}(h)}  as a red-dotted curve, calculated for $d=0.1\lambda_{0}$. It is in qualitative agreement with many-body calculations, but still shows a noticeable difference.  
The simplified pair-loss decay law Eq.~\eqref{eq:pairlaw} is thus not enough to fully describe the many-body subradiant stage quantitatively.  This is evidenced, in particular, by the running exponent $-\rmd \ln n_{\rm exc}/\rmd \ln\tau$ predicted by the pair decay process that differs 
from the numerically observed value. {A detailed analysis of the kinetic equation with the exact pair decay rates for periodic boundary conditions shows a  behavior that was surprising for us, see Fig.~\ref{fig:ring} in the End Matter.  One could naively expect the decay exponent to monotonically saturate towards $1/2$. Instead, it varies with time non-monotonically: it starts from values close to $0.4$, then rises, crosses $1/2$, reaches a maximum above $0.6$ for the smallest periods, at times expected to scale as $(\lambda_0/d)^4${, and finally returns to $1/2$ at even later times}.} {The large maximum and its shift to later times for smaller $d$ come from the excitations that remain just outside the light cone after a pair emission, which Eq.~\eqref{eq:pairlaw} discards.} To illustrate this, we show in Fig.~\ref{fig:modes}(h) also the predictions of the two-body kinetic equation
{Eq.~\eqref{eq:ringkin} from the End Matter, retaining  the excitations left after a pair emission. This equation agrees with the many-body simulations much better. The small remaining differences from the many-body Eq.~\eqref{eq:kinetic} are due to the finite size effects or the higher-order occupation terms.}}

\textit{Summary and outlook.}---To summarize, a fully excited array of atoms with strong nearest-neighbor hopping, first collectively emits an approximately universal 90\% fraction of the photons in the free space, and then decays with an  approximately  algebraic decay law {with a non-monotonic exponent at the later} many-body subradiance stage. Our current results present only a small step towards understanding the collective nonequilibrium dynamics of these systems. While the many-body configuration sampling seems to be a very powerful tool, it neglects the next-nearest-neighbor hoppings between the atoms, which exist in real systems, and  for zero next-neighbor hoppings it neglects 
the coherences between these configurations. The generalized Gibbs ensemble {may add} another layer of approximations noticeable at least in mesoscopic systems with few tens of atoms. The missing coherences might be captured by anomalous correlations, as in the Bardeen--Cooper--Schrieffer theory and in the theory of nonlinear spin waves~\cite{Zakharov1975}.
One can also expect more complicated behavior for other initial conditions{~\cite{Robicheaux2021}}.
It is somewhat heartwarming that, despite the ongoing AI revolution, which reframes the whole concept of theoretical research involving human scientists, an understanding of the many-body decay kinetics of arrays of hundreds of atoms might still remain a fundamental challenge for at least some weeks. State-of-the-art experimental quantum simulators~\cite{Douglas2026} may already probe some of the effects beyond what one can reliably calculate.

Finally, the competition of strong interactions and collective dissipation does not have to be restricted to one-dimensional arrays. It would be very interesting to learn what happens in even more complicated interacting systems, such as quantum Hall setups subjected to collective dissipation. Up to now, with certain notable exceptions~{\cite{Andolina2025,Enkner2025}}, such questions may still not have been in the focus of attention of researchers.

\begin{acknowledgments}
\textit{Acknowledgments.}---{I am grateful to Hadiseh Alaeian, Gregory Falkovich, Tom Manovitz, and Oren Raz for stimulating discussions.} I have used generative artificial intelligence tools (commercial OpenAI and Anthropic models, Astra 6.2, Fable 5.2, and mostly Opus 5.5) for analysis and numerics.  The writing is overwhelmingly my own, and the results remain my responsibility as well.

The first version of this preprint has omitted mentioning the talk by Lorenzo Rossi in the Benasque Quantum Optics meeting in July 2026, where the general idea of using the GGE for subradiance in 1D chains in free space has been discussed and $\alpha\approx 0.4$ has been mentioned.  Even though  I completely forgot that  talk, it still could have inspired me. I plan to  cite the manuscript  by Lorenzo Rossi, Alexander Poshakinskiy, Zala Lenarcic, Darrick Chang and co-workers, that is currently in preparation, once it appears on arXiv.

\textit{Data availability.}---The main results of the paper from Figs.~\ref{fig:nt}, \ref{fig:modes}, and \ref{fig:stringsnt} are available interactively~\cite{Explorer2026}. The same repository contains standalone Python code for the GGE kinetic equation and for the configuration sampling of the rate equation.
\end{acknowledgments}

\clearpage
\section*{End Matter}

{%
\textit{Quasi-universal initial fast decay.}---In Fig.~\ref{fig:nt}(d), the population for nearest-neighbor correlated loss~\cite{Pocklington2025,Daraban2026} first falls below that of independent atoms and later exceeds it. The time $\tau^*$ of this crossing, $n_{\rm exc}(\tau^*)=N\e^{-\tau^*}$, is calculated here for $\Gamma_{nn}=\Gamma_0$ and $\Gamma_{n,n\pm1}=\eta\Gamma_0/2$, where $\eta=1$ is the model of Refs.~\cite{Pocklington2025,Daraban2026} and $\eta=0$ corresponds to independent atoms. Far from the ends of the chain, the population per site $c_0=\langle\sigma_n^+\sigma_n^-\rangle$ and the bond coherence $c_1=\Re\langle\sigma_n^+\sigma_{n+1}^-\rangle$ do not depend on the site number $n$, and the master equation Eq.~\eqref{eq:master} gives
\begin{equation}\label{eq:crossexact}
\begin{aligned}
\frac{\rmd c_0}{\rmd\tau}&=-c_0-\eta c_1,\\
\frac{\rmd c_1}{\rmd\tau}&=-c_1+\eta\Big(D-\frac{c_0}{2}\Big)-\frac{\eta}{2}\,c_2 ,
\end{aligned}
\end{equation}
with $D=\langle\sigma_n^+\sigma_n^-\sigma_{n+1}^+\sigma_{n+1}^-\rangle$ and $c_2=\Re\langle c_n^\dag c_{n+2}^{\vphantom{\dag}}\rangle$.  Notably, the hopping $J$ does not enter these equations. For $\eta=0$ the atoms are uncorrelated, with $c_0=\e^{-\tau}$, $D=c_0^2$, and $c_2=0$. To leading order in $\eta$, Eq.~\eqref{eq:crossexact} then gives $c_1=\tfrac{\eta}{2}\e^{-\tau}(2-2\e^{-\tau}-\tau)$ and
\begin{equation}\label{eq:crossfirst}
\ln\frac{n_{\rm exc}(\tau)\,\e^{\tau}}{N}=\frac{\eta^2}{4}\Big[\tau^2-4\tau+4\big(1-\e^{-\tau}\big)\Big],
\end{equation}
so that the crossing occurs at $\tau^*\approx2.56$, the root of $\tau^*-2=2\e^{-\tau^*/2}$, where the right-hand side of Eq.~\eqref{eq:crossfirst} vanishes, for any $J$ and independently of $\eta$. The source of the coherence in Eq.~\eqref{eq:crossexact}, to leading order $c_0(c_0-1/2)$, changes sign when half of the atoms have decayed, which sets $\tau^*$ on the scale of $1/\Gamma_0$.

For $\eta=1$, the GGE equation~\eqref{eq:kinetic} is reduced far from the ends to a closed set of equations for $c_r=\Re\langle c_n^\dag c_{n+r}^{\vphantom{\dag}}\rangle$, the Fourier coefficients of the occupations, $f_k=c_0+2\sum_{r\geq1}c_r\cos rk$. With $r\geq1$,
\begin{multline}\label{eq:crosshier}
\frac{\rmd c_r}{\rmd\tau}=-c_r-\frac{c_{r-1}+c_{r+1}}{2}-2r\,c_r(c_0+c_1)\\
{}+\sum_{s=0}^{r-1}(c_s+c_{s+1})(c_{r-s}+c_{r-s-1}) ,
\end{multline}
which for $r=1$ is Eq.~\eqref{eq:crossexact} with $D=c_0^2-c_1^2$. Equation~\eqref{eq:crosshier} gives $\tau^*=2.28$ and $n_{\rm exc}(\tau^*)/N=0.10$. For $N=96$ and $\Gamma_{11}=\Gamma_{NN}=\Gamma_0/2$, Eq.~\eqref{eq:kinetic} gives $\tau^*=2.23$, and the calculation following Ref.~\cite{Pocklington2025} gives $2.25$ for $J=100\Gamma_0$ and $2.29$ for $J=10\Gamma_0$. The crossing for Eq.~\eqref{eq:kinetic} at $N=96$ occurs when $89.2\%$ of the photons have been emitted.

Equation~\eqref{eq:crosshier} is equivalent to the kinetic equation of Ref.~\cite{Daraban2026}, whose late-time solution decays as $n_{\rm exc}\propto\tau^{-1/2}/\ln\tau$. Solving Eq.~\eqref{eq:crosshier} with $8192$ coefficients up to $\tau=3\cdot10^5$, we find that this law is approached slowly: the local exponent $-\rmd\ln n_{\rm exc}/\rmd\ln\tau$ is still $0.55$ at $\tau=3\cdot10^5$ for the fully inverted initial state.}

\textit{Pair-loss law.}---Here we derive the pair-loss rates of Eq.~\eqref{eq:pairlaw} of the main text from the GGE kinetic equation, Eq.~\eqref{eq:kinetic}, at small occupations. A photon with the wave-vector component $q$ along the chain, in units of $1/d$, exists only for $|q|<q_c=2\pi d/\lambda_0$, where the Fourier transform of $\Gamma_{nm}/\Gamma_0$,
\begin{equation}\label{eq:one}
\gamma_q=\frac{3\pi}{2q_c}\Big(1-\frac{q^2}{q_c^2}\Big),\qquad |q|<q_c,
\end{equation}
is nonzero.
\begin{figure}[b]
\centering
\includegraphics{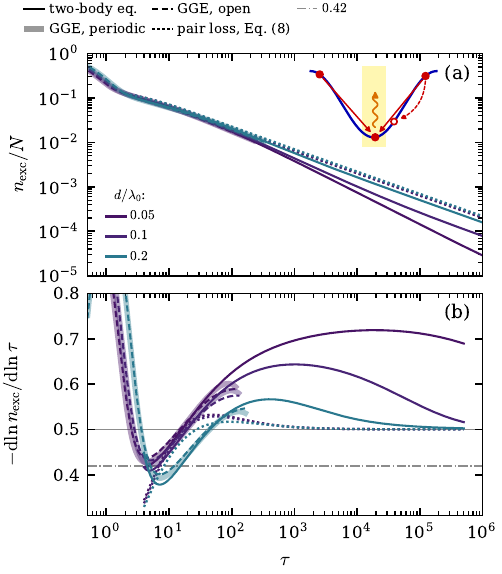}
\caption{(a) Number of excitations per atom and (b) local exponent $-\rmd\ln n_{\rm exc}/\rmd\ln\tau$ from $\tau/2$ to $2\tau$ for $d={0.05\lambda_0}$, $0.1\lambda_0$ and $0.2\lambda_0$ (colors), $|J|/\Gamma_0\to\infty$, and full inversion. Thick light lines show the GGE kinetic equation, Eq.~\eqref{eq:kinetic}, for periodic boundary conditions and dashed lines for the open chain, both for $N=96$ and up to the time at which $n_{\rm exc}$ falls below one. Solid lines show the two-body kinetic equation, Eq.~\eqref{eq:ringkin}, for periodic boundary conditions with $N=192$ serving as a momentum grid for a long ring, started from the occupations of Eq.~\eqref{eq:kinetic} at $\tau_0=2$. Dotted lines show the pair-loss law, Eq.~\eqref{eq:pairlaw}, started from the open-chain occupations of Eq.~\eqref{eq:kinetic} at $\tau_0=2$. Inset in (a): schematic illustration of the pair emission process on the dispersion curve $\omega_k$ for $J<0$. Two excitations near the Brillouin zone edge $k=\pi$ emit a photon and leave one excitation inside the light cone $|k|<q_c$ (shaded), or just outside it (dashed arrow, open circle).}
\label{fig:ring}
\end{figure}
For periodic boundary conditions the two-excitation emission rates are known exactly. The modes are plane waves, $c_k=N^{-1/2}\sum_{n}\e^{-\rmi kn}c_n$ with $c_n$ of Eq.~\eqref{eq:modes}, $k=2\pi(\nu+1/2)/N$ for an even and $k=2\pi\nu/N$ for an odd number of fermions. Every photon emission changes the fermion parity of the state. Two excitations in the modes $k_1$ and $k_2$ emit a photon with the wave-vector component $q$ along the chain and leave one excitation in the mode $p=k_1+k_2-q$ of the other set, inside the light cone or just outside it [inset of Fig.~\ref{fig:ring}(a)], at the rate
\begin{multline}\label{eq:ringrate}
r_{k_1,k_2\to p}=\frac{\gamma_q}{N}\Big|\langle0|c_p^{\vphantom{\dag}}\sum_{n=1}^N\e^{-\rmi qn}\sigma_n^-\,c_{k_2}^\dag c_{k_1}^\dag|0\rangle\Big|^2\\
=\frac{\gamma_q}{N^4}\Big|\sum_{n,m=1}^N\mathrm{sgn}(n-m)\,\e^{-\rmi(qn+pm)}\\
{}\times\big[\e^{\rmi(k_1n+k_2m)}-\e^{\rmi(k_2n+k_1m)}\big]\Big|^2\\
=\frac{\gamma_{k_1+k_2-p}}{N^2}\Big[\cot\frac{p-k_2}{2}-\cot\frac{p-k_1}{2}\Big]^2
\end{multline}
in units of $\Gamma_0$, with $\gamma_q$ of Eq.~\eqref{eq:one} taken modulo $2\pi$, $q=k_1+k_2-p$, and $|0\rangle$ the state with all atoms in the ground state. Keeping the terms of second order in the occupations and giving equal weights to the two sets of modes, the GGE kinetic equation, Eq.~\eqref{eq:kinetic}, becomes
\begin{multline}\label{eq:ringkin}
\frac{\rmd f_p}{\rmd\tau}=\sum_{k_1<k_2}f_{k_1}f_{k_2}\,r_{k_1,k_2\to p}-\gamma_pf_p\Big(1-\sum_{k\neq p}f_k\Big)\\
-f_p\sum_{k\neq p}f_k\sum_{p'}r_{p,k\to p'},
\end{multline}
where the first term is the gain of mode $p$ from pair emissions. To second order in the occupations, the term of Eq.~\eqref{eq:ringkin} $\propto \gamma_{p}$ is the expansion of the probability $f_p\prod_{k\neq p}(1-f_k)$ that $p$ is the only excitation, which then emits at the rate $\gamma_p$. However, the mode $k$ can be occupied with the probability $f_pf_k$, and then the mode $p$ is emptied at the total pair rate $\sum_{p'}r_{p,k\to p'}$ instead of $\gamma_p$, which gives the last term. Since Eq.~\eqref{eq:ringkin} is written to second order in the excitation density, it assumes $n_{\rm exc}/N\ll q_c$. For very small spacings, when only a few modes lie inside the light cone, this condition can fail early, and the decay rates of these modes can become unphysically negative. We have checked that for nearest-neighbor correlated loss, $\gamma_p=1+\cos p$, Eq.~\eqref{eq:ringkin} reduces at large $N$ to Eq.~\eqref{eq:crosshier} and to the kinetic equation of Ref.~\cite{Daraban2026}. For $k_{1,2}=\pi-\Delta k_{1,2}$ outside the light cone, $\gamma_{k_{1,2}}=0$, and the sum over $p'$ becomes an integral over $q$ at large $N$, which gives $N\sum_{p'}r_{k_1,k_2\to p'}\simeq(\Delta k_1-\Delta k_2)^2/4$ to leading order in $\Delta k_{1,2}$ and $q_c$, with $\gamma_q/(2\pi)$ integrating to $\Gamma_{nn}/\Gamma_0=1$.

In Fig.~\ref{fig:modes}(h) in the main text we have used Eq.~\eqref{eq:ringkin} with $N=192$ to examine the evolution of the populations starting from the GGE occupations of Eq.~\eqref{eq:kinetic} for the open chain at a time point $\tau\equiv \tau_{0}=2\approx \tau^{*}$, extended to the ring as an even function of $k$ about $\pi$. For $0.1\lambda_0\leq d\leq0.2\lambda_0$, the result agrees with Eq.~\eqref{eq:kinetic} within a few percent until only about two excitations remain.

Let us now obtain Eq.~\eqref{eq:pairlaw} of the main text from Eq.~\eqref{eq:ringkin}. 
Since the pair rate vanishes for $k_1=k_2$, the sum over $k$ in the last term of Eq.~\eqref{eq:ringkin}, the pair loss, can include $k=p$. For $f_{2\pi-k}=f_k$, the cross term of $(\Delta k_1-\Delta k_2)^2$ then cancels in this sum, and the pair loss becomes $-f_p\sum_kf_k(\Delta p^2+\Delta k^2)/(4N)$ with $\Delta p=\pi-p$, that of Eq.~\eqref{eq:pairlaw} with $N+1\to N$. Equation~\eqref{eq:pairlaw} further drops the gain, assuming that the excitation left after a pair emission lies inside the light cone and decays promptly. It also neglects the single-excitation decay terms compared to the pair loss.

{Since the decay rate in Eq.~\eqref{eq:pairlaw} grows as $\Delta k^2$,} modes farther from the Brillouin zone edge $\Delta k=0$ are less subradiant and decay faster, narrowing the peak. Let $\langle\Delta k^p\rangle$ denote the $p$th moment with weights $f_k/n_{\rm exc}$, and $f_\pi(\tau)$ the edge occupation at time $\tau$. Summing Eq.~\eqref{eq:pairlaw} over $k$, before and after multiplying it by $\Delta k^2$, results in
{\begin{equation}\label{eq:moments}
\begin{gathered}
\frac{\rmd n_{\rm exc}}{\rmd\tau}=-\frac{n_{\rm exc}^2\langle\Delta k^2\rangle}{2(N+1)},\quad
\frac{\rmd\langle\Delta k^2\rangle}{\rmd\tau}=-\frac{n_{\rm exc}\langle\Delta k^2\rangle^2}{2(N+1)},\\
\frac{n_{\rm exc}}{N+1}=f_\pi(\tau)\sqrt{\frac{\langle\Delta k^2\rangle}{2\pi}},
\end{gathered}
\end{equation}}%
where we have used $\langle\Delta k^4\rangle=3\langle\Delta k^2\rangle^2$ for a Gaussian peak. {Equation~\eqref{eq:moments} gives $n_{\rm exc}\propto\langle\Delta k^2\rangle\propto\tau^{-1/2}$ and $f_\pi(\tau)^2(N+1)/n_{\rm exc}=\mathrm{const}$.}

In Fig.~\ref{fig:ring} we compare the results from the approximate pair-loss kinetic equation 
Eq.~\eqref{eq:pairlaw}, the full two-body kinetic equation with the exact pair rates, Eq.~\eqref{eq:ringkin},
and the many-body  GGE kinetic equation. 
The calculation in
Fig.~\ref{fig:ring}(b) demonstrates a nontrivial nonmonotonic behavior of the decay exponent. The GGE kinetic equation confirms the rise of the exponent above $1/2$, while the later maximum is a prediction of Eq.~\eqref{eq:ringkin}. Equation~\eqref{eq:pairlaw} gives only a weak maximum, nearly independent of $d$. The large maximum is related to the gain term neglected in the pair-loss 
kinetic equation Eq.~\eqref{eq:pairlaw}
but retained in  Eq.~\eqref{eq:ringkin}.  This gain term builds a wide background of excitations away from $k=\pi$, which decays faster than the peak at $k=\pi$, since the pair rate grows with $(\Delta k_1-\Delta k_2)^2$. The excitation left after a pair emission has the wave vector $p=-(\Delta k_1+\Delta k_2+q)$ modulo $2\pi$, and it remains outside the light cone when $|\Delta k_1+\Delta k_2+q|>q_c$, contributing to a total decay exponent rising above $1/2$. For a narrow peak, the fraction of such emissions is proportional to $\langle\Delta k^2\rangle/q_c^2$. According to Eq.~\eqref{eq:moments}, $\langle\Delta k^2\rangle$ decreases as $\tau^{-1/2}$ at a rate that does not depend on $q_c$ for $q_c\ll1$. The exponent is therefore expected to decrease once the background outside the light cone is suppressed, roughly when $\langle\Delta k^2\rangle$ falls below $q_c^2$, which suggests a time scale growing as $q_c^{-4}\propto(\lambda_0/d)^4$ for subwavelength arrays.

\clearpage
\setcounter{section}{0}\setcounter{equation}{0}\setcounter{figure}{0}\setcounter{table}{0}
\renewcommand{\thesection}{S\arabic{section}}
\renewcommand{\theequation}{S\arabic{equation}}
\renewcommand{\thefigure}{S\arabic{figure}}
\renewcommand{\theHequation}{S\arabic{equation}}\renewcommand{\theHfigure}{S\arabic{figure}}\renewcommand{\theHtable}{S\arabic{table}}\renewcommand{\theHsection}{S\arabic{section}}%
\renewcommand{\topfraction}{0.95}\renewcommand{\textfraction}{0.05}\renewcommand{\floatpagefraction}{0.9}
\renewcommand{\thetable}{S\arabic{table}}
\setcounter{secnumdepth}{1}
\section*{Supplemental Material}\label{sec:supp}

\section{Configuration sampling}\label{app:conf}
\begin{figure}[t]
\centering
\includegraphics{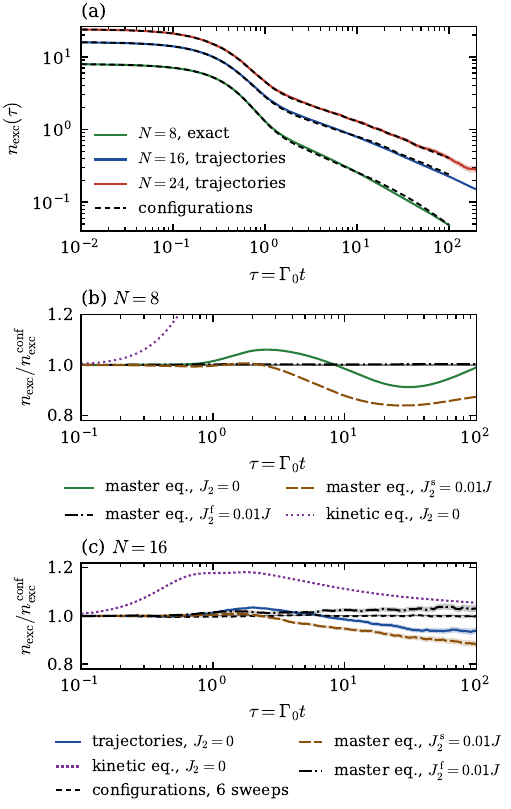}
\caption{(a) Mean number of excitations for $N=8,\,16$ and $24$ atoms with period $d=0.025\lambda_0$ and $J\approx-400\,\Gamma_0$. For $N=16$ and $24$, solid lines show the quantum-jump trajectories of the full master equation, Eq.~\eqref{eq:master} with Eq.~\eqref{eq:H} ($\smallNtrajsixteen$ and $\smallNtrajtwentyfour$ trajectories), with shading of one standard error, and dashed lines show the results of the many-body configuration sampling of Eq.~\eqref{eq:rate}, 2000 trajectories for each size. For $N=8$, the solid line shows the exact solution of Eq.~\eqref{eq:master} and the dashed line the exact solution of Eq.~\eqref{eq:rate}. (b) Ratio of $n_{\rm exc}$ from the exact solution of Eq.~\eqref{eq:master} to $n_{\rm exc}^{\rm conf}$ from the exact solution of Eq.~\eqref{eq:rate} (all configurations, no sampling): at $J_2^{\rm s}=J_2^{\rm f}=0$, with the fermion hopping of Eq.~\eqref{eq:J2}, $J_2^{\rm f}=0.01J$, included in both solutions, and with the spin exchange of Eq.~\eqref{eq:J2s}, $J_2^{\rm s}=0.01J$, divided by $n_{\rm exc}^{\rm conf}$ at $J_2=0$. The dotted line shows the same ratio for the kinetic equation, Eq.~\eqref{eq:kinetic}, at $J_2=0$. (c) The ratio to $n_{\rm exc}^{\rm conf}$ of $n_{\rm exc}$ from the trajectories of (a), from Eq.~\eqref{eq:kinetic} (dotted), from the configuration sampling with 6 sweeps instead of 48 (dashed, $42\,000$ trajectories), and from the master equation with $J_2^{\rm f}=0.01J$ and $J_2^{\rm s}=0.01J$ ($16\,683$ trajectories each), normalized as in (b).}
\label{fig:smallN}
\end{figure}

Here, we provide more details for the Monte-Carlo kinetic simulations following Eq.~\eqref{eq:rate}.
A trajectory stays in the Slater determinant $|A\rangle$ with the set $A$ of occupied modes for a waiting time that is exponentially distributed in $\tau$ with rate $K_A$. For eigenvalues $g_\mu$ and real orthonormal eigenvectors $U_{n\mu}$ of $\Gamma/\Gamma_0$, the jump operators and total rate are
\begin{equation}\label{eq:KA}
\begin{aligned}
L_\mu&=\sqrt{g_\mu}\sum_n U_{n\mu}^{\vphantom{-}}\sigma_n^-,\\
K_A&=\sum_\mu\langle A|L_\mu^\dag L_\mu^{\vphantom{\dag}}|A\rangle
=\sum_{n,m}\frac{\Gamma_{nm}}{\Gamma_0}\langle A|\sigma_n^+\sigma_m^-|A\rangle .
\end{aligned}
\end{equation}
By Eq.~\eqref{eq:modes}, each matrix element in Eq.~\eqref{eq:KA} is a fermion average that contains the string, the fermion parity of the sites in between. In a Slater determinant such averages reduce to determinants of the two-point fermion correlations, which are evaluated in polynomial time. Channel $\mu$ is drawn with probability given by its share of $K_A$. The final set $A'$ is then drawn with probability $|\langle A'|L_\mu|A\rangle|^2/\langle A|L_\mu^\dag L_\mu^{\vphantom{\dag}}|A\rangle$ by 48 sweeps of a Markov chain that starts from $A$ with one mode removed, each sweep redrawing every empty mode from its exact conditional probability given the other modes and moving pairs of empty modes with acceptance given by the ratio of the new and old probabilities. Since the chain starts from $A$ with one mode removed, too few sweeps return sets that differ from $A$ only by one removed mode too often, which leaves the photon emission rate $K_A$ of a given set unchanged but distorts the occupations of the sets reached, most visibly by an excess occupation of the modes with the smallest $\nu$ during the burst. For $N=16$, $n_{\rm exc}$ from 6 sweeps is compared with the exact solution of Eq.~\eqref{eq:rate} in Fig.~\ref{fig:smallN}(c). {For $N=96$, one trajectory needs at most about $0.3$~GB of memory.}

The kinetic Monte Carlo simulation of Eq.~\eqref{eq:rate} has been verified against the exact solution of the rate equation for small systems.  It is also tested against the quantum-jump trajectories of  the full master equation Eq.~\eqref{eq:master} with Eq.~\eqref{eq:H} for $N=16$ and $24$ at $d=0.025\lambda_0$, where the dipolar nearest-neighbor coupling is $J\approx -400\,\Gamma_0$ (Fig.~\ref{fig:smallN}). 
For $0<\tau\leq100$ the mean populations from the trajectories and from Eq.~\eqref{eq:rate} differ by at most $\smallNz$ combined standard errors, and their slopes on $5\leq\tau\leq22$ agree within $\smallNdslope$.

\textit{Effect of neglected coherences.}---For $N=8$, the exact solution of Eq.~\eqref{eq:master} deviates from Eq.~\eqref{eq:rate} without next-nearest-neighbor hopping ($J_2=0$) because of the neglected coherences within degenerate levels. Most of these degeneracies come from the symmetry $\omega_k+\omega_{\pi-k}=0$ of the dispersion. Keeping the coherences between degenerate configurations in Eq.~\eqref{eq:rate} reproduces the exact solution of Eq.~\eqref{eq:master} at $J_2=0$, up to corrections that decrease as $1/J^2$. The exact solution of the master equation, Eq.~\eqref{eq:master}, agrees with the rate equation, Eq.~\eqref{eq:rate}, much better once a small next-nearest-neighbor hopping of the fermions, $J_2^{\rm f}=0.01J$, is added to Eq.~\eqref{eq:H} as
\begin{equation}\label{eq:J2}
\begin{aligned}
H_2^{\rm f}&=J_2^{\rm f}\sum_{n=1}^{N-2}\big(c_n^\dag c_{n+2}^{\vphantom{\dag}}+c_{n+2}^\dag c_n^{\vphantom{\dag}}\big)\\
&=J_2^{\rm f}\sum_{n=1}^{N-2}\big[\sigma_n^+\big(1-2\sigma_{n+1}^+\sigma_{n+1}^-\big)\sigma_{n+2}^-+{\rm H.c.}\big],
\end{aligned}
\end{equation}
lifts the degeneracies [Fig.~\ref{fig:smallN}(b)]. In terms of the atoms, Eq.~\eqref{eq:J2} is the exchange between second neighbors multiplied by the parity $1-2\sigma_{n+1}^+\sigma_{n+1}^-$ of the atom in between, rather than a regular next-nearest-neighbor hopping. The actual next-nearest-neighbor hopping between the atoms does not have this parity factor,
\begin{equation}\label{eq:J2s}
H_2^{\rm s}=J_2^{\rm s}\sum_{n=1}^{N-2}\big(\sigma_n^+\sigma_{n+2}^-+\sigma_{n+2}^+\sigma_n^-\big),
\end{equation}
and is not a hopping of free fermions. While the artificial hopping between the fermions, $J_2^{\rm f}=0.01J$, reduces the largest discrepancy between the exact solutions of Eq.~\eqref{eq:master} and Eq.~\eqref{eq:rate} to below $0.3\%$ [black dash-dotted curve in Fig.~\ref{fig:smallN}(b)], the actual hopping between the atoms, $J_2^{\rm s}=0.01J$, reduces it only during the burst and increases it at late times [brown dashed curve in Fig.~\ref{fig:smallN}(b)]. Figure~\ref{fig:smallN}(c) shows the same comparison for $N=16$, where the exact solution of Eq.~\eqref{eq:master} is replaced by the quantum-jump trajectories with $J_2^{\rm f}=0.01J$ and $J_2^{\rm s}=0.01J$. For $N=16$, the trajectories with $J_2^{\rm f}=0.01J$ lie up to approximately $4\%$ above the solution of Eq.~\eqref{eq:rate} with the same hopping [black dash-dotted curve in Fig.~\ref{fig:smallN}(c)]. For this size, most configurations have another configuration with the same number of excitations closer than $\Gamma_0$ in energy even at $J_2^{\rm f}=0.01J$, so that the coherences between them might not be negligible. Importantly, even for a strongly subwavelength atom array in free space with $d=0.2\lambda_0$, where $J=-1.1\,\Gamma_0$, the dipole-dipole coupling between second neighbors is $J_2^{\rm s}\approx0.06J$. It is not clear to us at the moment how to build a reliable theory for such a setup in the many-body regime.

\section{GGE kinetic equation}\label{app:strings}
Here we evaluate the kinetic equation, Eq.~\eqref{eq:kinetic}, in the standing-wave basis of the open chain. The GGE built from the mode occupations alone is diagonal in the configurations $|A\rangle$, so that Eq.~\eqref{eq:kinetic} neglects the same coherences within degenerate energy levels as Eq.~\eqref{eq:rate}.
The chain is open, with sites $n=1,\ldots,N$. Hence the modes are the standing waves of Eq.~\eqref{eq:modes}, which vanish at $n=0$ and $n=N+1$, the strings of Eq.~\eqref{eq:modes} start at site $1$, and the decay matrix of Eq.~\eqref{eq:gamma} is taken for the $N$ sites without periodic continuation. The initial condition is full inversion, $f_k(0)=1$ for all $N$ modes. This state is a single Slater determinant and coincides with the GGE at $\tau=0$. Equation~\eqref{eq:kinetic} gives
\begin{equation}\label{eq:X}
\begin{aligned}
\frac{\rmd f_k}{\rmd\tau}&=\sum_{n,m}{\psi_k}(n)\,K_{nm}\,{\psi_k}(m),\\
C_{nm}&=\sum_k{\psi_k}(n)\,f_k\,{\psi_k}(m),\\
K_{nm}&=\sum_{n',m'}\frac{\Gamma_{n'm'}}{\Gamma_0}
\Re\big\langle\sigma_{n'}^+[c_n^\dag c_m^{\vphantom{\dag}},\sigma_{m'}^-]\big\rangle .
\end{aligned}
\end{equation}
\begin{figure}[t]
\centering
\includegraphics{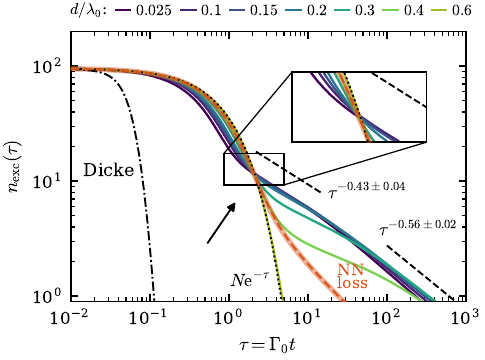}
\caption{Same as Fig.~\ref{fig:nt}(d) in the main text, but with the results of the GGE kinetic equation, Eq.~\eqref{eq:kinetic}, instead of the configuration sampling.}
\label{fig:stringsnt}
\end{figure}
The string of Eq.~\eqref{eq:modes} between two sites is the fermion parity of the sites in between, equal to $\pm1$ for an even or odd number of fermions there. In the Gaussian state $\rho_{\rm GGE}$ the average of this parity over a set of sites is the determinant of $1-2C$ restricted to these sites. Since the chain is open, only these parities of intervals enter, and the parity of the total fermion number, which would enter the terms that cross the ends of a closed ring, does not. More implementation details can be found in Ref.~\cite{Explorer2026}.

 We have checked that, for the nearest-neighbor decay matrix $\Gamma_{nn}=\Gamma_0$, $\Gamma_{n,n\pm1}=\Gamma_0/2$~\cite{Pocklington2025}, the translation-invariant limit of Eq.~\eqref{eq:kinetic}, Eq.~\eqref{eq:crosshier} in the End Matter, is equivalent to the kinetic equation of Ref.~\cite{Daraban2026} after shifting the momentum by $\pi$ and setting $\Gamma_0=2\Gamma$, where $\Gamma$ is their bond loss rate. Reference~\cite{Pocklington2025} solves the underlying spin master equation exactly by fermionic Gaussian trajectories. 

 Figure~\ref{fig:stringsnt} 
is the same as Fig.~\ref{fig:nt}(d) in the main text, but obtained using  $n_{\rm exc}(\tau)$ from Eq.~\eqref{eq:kinetic} for the free-space emission model. {The configuration sampling and Eq.~\eqref{eq:kinetic} agree within a few percent at least below $\tau=100$.}
The solutions of Eq.~\eqref{eq:ringkin} of the End Matter shown in Fig.~\ref{fig:ring} are computed for $N=192$; they depend weakly on $N$ and describe $n_{\rm exc}/N$ for $N\to\infty$.

\end{document}